\documentclass[nofootinbib,aps,a4paper,11pt,letterpaper,superscriptaddress,onecolumn,showkeys,times,eqsecnum]{revtex4-2}
\usepackage{amsmath}
\usepackage{amsmath,tabstackengine}
\usepackage{amsfonts}
\usepackage{tabularx}
\usepackage{framed}
\usepackage{nccmath} 
\usepackage[utf8]{inputenc}
\usepackage{amsmath}
\usepackage{colortbl}
\usepackage{array}       
\usepackage{tabularx}     
\usepackage{lipsum} 
\usepackage{mathtools} 
\usepackage{array}
\usepackage{multirow}
\usepackage{makecell}
\usepackage{booktabs}
\usepackage{graphicx}
\usepackage{multirow}
\usepackage{color}
\usepackage{braket}
\usepackage{dcolumn}
\usepackage{siunitx}
\usepackage{bm,url}
\usepackage{colortbl}
\usepackage[linktocpage]{hyperref}
\usepackage{subfigure}
\usepackage{amsfonts}
\usepackage{todonotes}
\usepackage[usenames,dvipsnames,svgnames]{xcolor}  
\usepackage{hyperref}   

\definecolor{purple}{rgb}{1,0,1}
\definecolor{lime}{HTML}{A6CE39} 

\newcommand{\orcidicon}{%
	\begin{tikzpicture}
		\draw[lime, fill=lime] (0,0) 
		circle [radius=0.16] 
		node[white] {{\fontfamily{qag}\selectfont \tiny ID}};
		\draw[white, fill=white] (-0.0625,0.095) 
		circle [radius=0.007];
	\end{tikzpicture}	\hspace{-2mm}
}

\newcommand\orcidClaudio{{\href{https://orcid.org/0000-0001-6022-459X}{\orcidicon}}}

\newcommand\orcidMargarida{{\href{https://orcid.org/0000-0003-2231-4978}{\orcidicon}}}

\begin{document}

	\title{Cosmological Perturbations in $f(R)$ Weyl Connection Gravity}
\author{\textbf{Margarida Lima}\orcidMargarida\!\!}
\email{margarida.a.lima@tecnico.ulisboa.pt}
\affiliation{Departamento de F\'{i}sica, Instituto Superior T\'{e}cnico, Universidade de Lisboa,
	Av. Rovisco Pais, 1049-001 Lisboa, Portugal}
\affiliation{Centro de An\'{a}lise Matem\'{a}tica, Geometria e Sistemas Din\^{a}micos, Departamento de Matemática, Instituto Superior T\'{e}cnico, Universidade de Lisboa, Av. Rovisco Pais, 1049-001 Lisbon, Portugal}
\affiliation{OKEANOS–Instituto de Investigaç\~{a}o em Ci\^{e}ncias do Mar, Universidade dos Açores,
	Rua Prof. Doutor Frederico Machado, 4, 9900-140 Horta, Portugal}

\author{ \textbf{Cl\'{a}udio Gomes}\orcidClaudio\!\!}
\email{claudio.gomes@fc.up.pt}
\affiliation{OKEANOS–Instituto de Investigaç\~{a}o em Ci\^{e}ncias do Mar, Universidade dos Açores,
	Rua Prof. Doutor Frederico Machado, 4, 9900-140 Horta, Portugal}
\affiliation{Centro de F\'{i}sica das Universidades do Minho e do Porto,
	Rua do Campo Alegre s/n, 4169-007 Porto, Portugal}

\begin{abstract}
We investigate cosmological perturbations in \(f(\bar{R})\) Weyl connection gravity, focusing on how Weyl non-metricity affects their evolution and cosmological implications. Starting from the background dynamics, we identify two distinct quasi-de Sitter inflationary regimes and examine how the evolution of the Weyl sector influences the perturbation equations. We analyze the scalar, vector and tensor perturbations, highlighting the main modifications with respect to the standard cosmological scenario. In the vector sector, the constraint equations eliminate the transverse perturbation of the Weyl vector, showing that no independent vector degree of freedom is present, although the evolution of metric vector perturbations is modified. In a particular inflationary sub-regime, the Weyl contribution compensates the standard \(a^{-2}\) decay of vector perturbations. In the tensor sector, gravitational waves propagate at the speed of light, while the Weyl connection modifies their damping during inflation, also affecting the evolution of the decaying mode. For scalar perturbations, we discuss the gravitational slip parameter, the effective Newton coupling and the lensing potential, which provide relevant quantities for characterizing the modified gravitational interaction and its observational signatures. Finally, we derive a generalized Layzer--Irvine equation for pressureless matter, showing that the Weyl contribution modifies the evolution of gravitational potential energy and, consequently, the relation between kinetic and potential energies during cosmic structure formation. Our results illustrate the effects of Weyl non-metricity on cosmological perturbations and identify possible consequences for the evolution of the Universe and the formation of large-scale structures.

\end{abstract}
\maketitle

\section{Introduction}

General Relativity (GR) is the current best gravity theory, despite leaving open several problems at cosmological scales. These include the early Universe accelerating phase known as inflation, and the nature of the late time acceleration period driven by an unknown dark energy, as well as the nature of the missing mass effect on galaxies and clusters of galaxies known as dark matter. One way to address these issues is to look into modifications of GR.  Among them, f(R) gravity is the most studied extension, replacing the Einstein–Hilbert Lagrangian with a general function of the Ricci scalar \cite{Sotiriou:2008,DeFelice:2010}. Further generalizations allow a non-minimal coupling between curvature and matter \cite{Bertolami:2007}. This model has the strinking feature of having an extra force term for perfect fluids, which depended on the explicit form of the Lagrangian density, due to the non-conservation of the energy-momentum tensor \cite{Bertolami:2008perfectfluids}. Moreover, this model has been studied in several astrophysical and gravitational scenarios \cite{Bertolami:2009ic,Gomes:2014,Bertolami:2015bhs,Gomes:2018gws,Ferreira:2019gav,Gomes:2020qhl,March:2021mqu,Bertolami:2022magnetic,Gomes:2022jcs,Bertolami:2023bih}.

Another route beyond GR is to relax the Riemannian assumption that the metric is covariantly constant. In Weyl geometry, a vector field $A_\lambda$ sources a non-metricity of the form $\nabla_{\lambda}g_{\mu\nu}=A_{\lambda}g_{\mu\nu}$, an idea that goes back to Weyl's attempt to unify gravity and electromagnetism \cite{Weyl:1918ib}. Likewise the metric version, the non-minimally coupled matter-curvature coupling model can be built on the generalized curvature $\bar{R}$ of the Weyl connection \cite{Gomes:2019weyl}. In this theory, the variation with respect to the Weyl vector gives a constraint equation that reduces the field equations to second order. It has been shown that Ostrogradsky ghost instabilities can be avoided under suitable conditions and that this model admits stable cosmological solutions \cite{Baptista:2019wdu,Baptista:2020adz}. Moreover, black hole solutions and shadows, as well as the weak field and solar system test have been analysed in this model \cite{Lima:2024,Gomes:2026qgm,Gomes:2025weakfield,Khodadi:2026lxy} Despite this progress, cosmological perturbations in this framework have only been briefly discussed in Ref. \cite{Lima:2025ztp}. This is the gap the present work fills.

\section{Non-Minimally Coupled Weyl Connection Theory}
\label{NMCWCT-section}

In Riemannian geometry, the metric tensor $g_{\mu\nu}$ is covariantly constant, with its covariant derivative vanishing by definition. More general geometric frameworks allow for a non-vanishing covariant derivative of the metric, giving rise to the non-metricity. A particular case is the so-called Weyl connection gravity, where a non-vanishing vector field influences the geometry through a specific coupling to the metric. This coupling modifies the connection, leading to non-metricity of the form:
\begin{equation}
    \bar{\nabla}_\lambda g_{\mu\nu}=A_\lambda g_{\mu\nu},\label{covariant-deriv-eq}
\end{equation}
where $A_\lambda$ is the Weyl vector\cite{Weyl:1918ib} and the generalized covariant derivative is given by
\begin{equation}
	\bar{\nabla}_\lambda g_{\mu\nu}=\nabla_\lambda g_{\mu\nu}-\bar{\bar{\Gamma}}^\rho_{\mu\lambda}g_{\rho\nu}-\bar{\bar{\Gamma}}^\rho_{\nu\lambda}g_{\rho\mu},
 \label{relation1}
\end{equation}
where $\nabla_\lambda$ is the usual covariant derivative with Levi--Civita connection, and $\bar{\bar{\Gamma}}^\rho_{\mu\nu}=-\frac{1}{2}\delta^\rho_{\mu}A_\nu-\frac{1}{2}\delta^\rho_\nu A_\mu+\frac{1}{2}g_{\mu\nu}A^{\rho}$ is the deflection tensor which reflects the Weyl non-metricity. 

Considering the generalized connection, $\bar{\Gamma}^\rho_{\mu\nu}=\Gamma^\rho_{\mu\nu}+\bar{\bar{\Gamma}}^\rho_{\mu\nu}$, the generalized Ricci tensor is given by
\begin{equation}
\hspace{-1cm}	\bar{R}_{\mu\nu}=R_{\mu\nu}+\frac{1}{2}A_\mu A_\nu +\frac{1}{2}g_{\mu\nu} \left(\nabla_\lambda-A_\lambda\right)A^\lambda +\tilde{F}_{\mu\nu}+\frac{1}{2}\left(\nabla_\mu A_\nu+\nabla_\nu A_\mu\right)=R_{\mu\nu}+\bar{\bar{R}}_{\mu\nu},
	\label{Riccitensor}
\end{equation}
where $R_{\mu\nu}$ is the usual Ricci tensor and $\tilde{F}_{\mu\nu}=\partial_\mu A_\nu-\partial_\nu A_\mu$ is the Weyl field strength tensor. 

Taking the trace of the generalized Ricci tensor yields the scalar curvature associated with the generalized connection, which can be expressed as
\begin{equation}
	\bar{R}=R+3\nabla_\lambda A^\lambda-\frac{3}{2}A_\lambda A^\lambda=R+\bar{\bar{R}},
    \label{RicciScalar}
\end{equation}
where $R$ is the usual Ricci curvature.\\

We now consider a gravitational model in which the dynamics of the system are governed by an action constructed from the generalized curvature $\bar{R}$ and the coupling that characterize the theory. The corresponding action can be written as\cite{Gomes:2019weyl}
\begin{equation}
    S=\int [\kappa f_1(\bar{R})+f_2(\bar{R})\mathcal{L}]d^4x,\label{NMWCG-action}
\end{equation}
where $\kappa=(16\pi G)^{-1}$ with $G$ the Newton constant and $\mathcal{L}$ denotes the matter Lagrangian density. The functions $f_1(\bar{R})$ and $f_2(\bar{R})$ are generic functions of the generalized scalar curvature and characterize the gravitational and matter sectors of the theory, respectively. In particular, $f_1(\bar{R})$ is a function that generalizes the gravitational contribution to the action, while $f_2(\bar{R})$ describes a non-minimal coupling between the matter sector and the geometry through its dependence on the curvature scalar. In what follows, without loss of generality, we set $\kappa=1$.

Varying the action with respect to the vector field, up to boundary terms, yields a constraint-like equation given by
\begin{equation}
 	\nabla_\lambda \Theta(\bar{R})=-A_\lambda \Theta(\bar{R}), 
 	\label{NMCWG-constraint-eqs}
 \end{equation}
where $\Theta(\bar{R})=F_1(\bar{R})+F_2(\bar{R})\mathcal{L}$ and $F_i=\frac{\mathrm{d}f_i(\bar{R})}{\mathrm{d}\bar{R}}$, with $i\in\{1,2\}$. 

The resulting field equations are obtained from varying the action with respect to the metric tensor, and take the form:
\begin{equation}
    \bar{R}_{(\mu\nu)} \Theta(\bar{R})-\frac{1}{2}g_{\mu\nu}f_1(\bar{R})=\frac{f_2(\bar{R})}{2}T_{\mu\nu},
 	\label{NMCWG-field-eqs}
 \end{equation}
where $\bar{R}_{(\mu\nu)}$ represents the symmetric part of the generalized Ricci tensor, obtained by symmetrizing the indices $\mu$ and $\nu$.

The trace of the metric field equations is such that
\begin{equation}
    \Theta(\bar{R})\bar{R}-2f_1(\bar{R})=\frac{1}{2}f_2(\bar{R})T,
 	\label{NMCWG-trace-eq}
\end{equation}
where $T=g^{\mu\nu}T_{\mu\nu}$. 

Substituting the previous relation into Equation (\ref{NMCWG-field-eqs}), the field equations can be recast in the following trace-free form 
\begin{equation}
    \left( \bar{R}_{(\mu\nu)}-\frac{1}{4}g_{\mu\nu}\bar{R} \right)\Theta(\bar{R})=\frac{1}{2}f_2(\bar{R})\left( T_{\mu\nu}-\frac{1}{4}g_{\mu\nu}T \right). 
 	\label{NMCWG-traceless-eqs}
\end{equation}
It is worth noting that the constraint given by Equation (\ref{NMCWG-constraint-eqs}) reduces the theory to a second-order formulation, as reflected in the field equations (\ref{NMCWG-field-eqs}). This feature is particularly relevant from the perspective of stability, as it can prevent the emergence of ghost instabilities, as demonstrated in Ref. \cite{Baptista:2020adz}, provided that the appropriate conditions are satisfied.

Taking the covariant divergence of the field equations leads to a non-conservation equation for the energy-momentum tensor, which can be written as
\begin{equation}
	\nabla_\mu T^{\mu\nu}=\frac{2}{f_2(\bar{R})}\left[ \frac{1}{2}F_2(\bar{R})\left( g^{\mu\nu}\mathcal{L}-T^{\mu\nu} \right)\nabla_\mu R+\nabla_\mu(\Theta(\bar{R}) B^{\mu\nu})-\frac{1}{2}\left(F_1(\bar{R})g^{\mu\nu}+F_2(\bar{R})T^{\mu\nu}\right)\nabla_\mu \bar{\bar{R}} \right],
	\label{nonconserveq}
\end{equation}
where $B^{\mu\nu}=\frac{3}{2}A^\mu A^\nu+\frac{3}{2}g^{\mu\nu}(\nabla_\lambda-A_\lambda)A^{\lambda}$. In this model, the non-conservation of the energy-momentum tensor receives contributions from both the non-minimal curvature–matter coupling and the Weyl vector associated with non-metricity, with both mechanisms contributing to the exchange between the geometric and matter sectors.\\ 

A key feature of this framework is that the metric and the Weyl vector are treated as independent geometric ingredients of the theory, with both contributing to the generalized curvature and entering the dynamical formulation of the theory. In particular, the gravitational dynamics are governed by the generalized Ricci curvature associated with the Weyl connection, incorporating contributions from both the metric and non-metric contributions.

\section{Background Equations in the Minimal Case}
\label{BackgroundSection}

In order to investigate the impact of Weyl non-metricity on cosmological perturbations, we restrict our analysis to the minimally coupled case, $f_2(\bar{R})=1$. Accordingly, we define $\Theta(\bar{R})=F_1(\bar{R})$ and, for simplicity, denote $f_1(\bar R)$ by $f(\bar R)$.

We consider a spatially flat Friedmann–Lemaître–Robertson–Walker (FLRW) background, described in conformal time by
\begin{equation}
    d\tilde{s}^2=a^2(\eta) \left( -d\eta^2+\delta_{ij}dx^i dx^j \right),
    \label{Background-Metric}
\end{equation}
where $a(\eta)$ is the scalar factor. Consistently with the cosmological principle, the background Weyl vector is assumed to take the form: $\tilde{A}_\mu=\left(2A(\eta),0,0,0\right)$. 

The constraint equation \ref{NMCWG-constraint-eqs},evaluated on this background, relates the Weyl vector to the time evolution of $F(\bar{\tilde{R}})$,
\begin{equation}
    F'(\tilde{\bar{R}})=-2A(\eta) F(\tilde{\bar{R}}),
    \label{Constraint-Backg}
\end{equation}
where a prime denotes differentiation with respect to conformal time.

We further assume that the matter content of the Universe is described by a perfect fluid, with energy-momentum tensor $\tilde{T}_{\mu\nu}=a^2(\eta) \text{diag}(\rho,P,P,P)$, where $\rho$ and $P$ denote the background energy density and pressure, respectively. 

The independent background field equations (\ref{NMCWG-field-eqs}) then become
\begin{subequations}
\begin{align}
-6\left(\mathcal{H}'-A' \right) F(\tilde{\bar{R}}) + a^{2}(\eta)f(\tilde{\bar{R}}) &= a^{2}(\eta) \rho, \label{eq:bg00}\\
2\left( \mathcal{H}'-A'+2(\mathcal{H}-A)^2 \right)F(\tilde{\bar{R}}) - a^{2}(\eta)f(\tilde{\bar{R}}) &= a^{2}(\eta) P. \label{eq:bgii}
\end{align}
\label{Background-field-equations}
\end{subequations}
Here, $\mathcal H=a'/a$ is the conformal Hubble parameter.

Considering this background, the only non-vanishing equation in the non-conservation law for the energy--momentum tensor (\ref{nonconserveq}) is
\begin{equation}
    \rho'+3\mathcal{H}(\rho+P)=0.
    \label{Background-EMT-equation}
\end{equation}

For this background, using the metric (\ref{Background-Metric}) and the non-perturbed Weyl vector, and considering a minimal coupling, the so-called non-conservation law for the energy–-momentum tensor is, in fact, a conservation law since the right-hand side of equation (\ref{nonconserveq}) is zero.

An equivalent combination of the background field equations is obtained from their trace-free part (\ref{NMCWG-traceless-eqs}):
\begin{equation}
    \left( -\left( \mathcal{H}'-A' \right)+\left( \mathcal{H}-A \right)^2 \right)F(\tilde{\bar{R}})=\frac{1}{4}a^2(\eta)(\rho+P). 
    \label{traceless-background}
\end{equation}

The generalized scalar curvature evaluated on the background is given by
\begin{equation}
    \tilde{\bar R}=\frac{6}{a^2} \left[\mathcal{H}'-A'+(\mathcal{H}-A)^2\right].
    \label{eq:generalized_curvature}
\end{equation}

Combining the background field equations \eqref{eq:bg00} and \eqref{eq:bgii}, and considering $F(\tilde{\bar R})\neq0$, we obtain the following relation:
\begin{equation}
    (\mathcal H-A)^2
=
\frac{a^2}{12F(\tilde{\bar R})}
\left(2f(\tilde{\bar R})+\rho+3P\right).
\end{equation}
Alternatively, using Equation~\eqref{eq:generalized_curvature} together with Equation~(\eqref{eq:bg00}, the same relation can be expressed as
\begin{equation}
    (\mathcal{H}-A)^2  =\frac{a^2}{6F(\tilde{\bar R})}\left(\rho+ \tilde{\bar R} F(\tilde{\bar R})- f(\tilde{\bar R}) \right).
\end{equation}
This equation provides a useful background constraint relating the conformal expansion rate, the Weyl vector and the matter content of the Universe. In particular, it makes explicit how the Weyl contribution modifies the relation between the expansion rate and the matter and curvature sectors.

An expanding and accelerating Universe must satisfy
\begin{equation}
    \mathcal H>0,\qquad \mathcal H'>0.
    \label{eq:acceleration_condition}
\end{equation}
Using the background field equation \eqref{eq:bg00}, we can express the conformal Hubble parameter derivative as
\begin{equation}
    \mathcal{H}'=A'+\frac{a^2}{6F(\tilde{\bar R})}(f(\tilde{\bar R})-\rho).
    \label{eq:Hprime}
\end{equation}
Consequently, the condition for accelerated expansion becomes
\begin{equation}
    A'+\frac{a^2}{6F(\tilde{\bar R})}(f(\tilde{\bar R})-\rho)>0
\end{equation}
This condition shows explicitly that accelerated expansion depends not only on the matter and curvature contributions, but also on the time evolution of the background Weyl vector.

\subsection{Inflationary regime and dimensionless parameters}

We now introduce dimensionless parameters that characterize the cosmological evolution and the contribution of the Weyl vector. The Hubble slow-roll parameter is defined as
\begin{equation}
    \epsilon\equiv
-\frac{\dot H_{\mathrm{phys}}}{H_{\mathrm{phys}}^2}
=1-\frac{\mathcal H'}{\mathcal H^2},
\label{eq-H-phys}
\end{equation}
where $H_{\mathrm{phys}}=\mathcal H/a$ is the physical Hubble parameter and the dot denotes differentiation with respect to cosmic time. 

For an expanding Universe, accelerated expansion requires $\mathcal H>0$ and $\epsilon<1$. In particular, a quasi-de Sitter expansion corresponds to the slow-roll regime, characterized by $|\epsilon|\ll1$.

Assuming $F(\tilde{ \bar{R}})\neq 0$ and $\mathcal H\neq 0$, the Weyl sector is conveniently described by the following dimensionless parameters:
\begin{equation}
    \epsilon_F\equiv-\frac{F'(\tilde{\bar{R}})}{2\mathcal H F(\tilde{\bar{R}})},
\qquad
s_A\equiv\frac{A'}{\mathcal H^2}.
\label{Weyl-parameters}
\end{equation}

Using the background constraint (\ref{Constraint-Backg}), we immediately obtain $\epsilon_F=\frac{A}{\mathcal H}$. Thus, $\epsilon_F$ measures the relative contribution of the background Weyl vector with respect to the conformal Hubble parameter, while also characterizing the time evolution of the function $F(\tilde{\bar R})$.

The parameters $\epsilon_F$ and $s_A$ are related through their definitions. Introducing the number of e-folds, $N=\ln a$, we find
\begin{equation}
    s_A=\frac{\mathrm{d}\epsilon_F}{\mathrm{d}N} +\epsilon_F(1-\epsilon).\label{sA-relation}
\end{equation}

Consequently, these two parameters are not independent.

In terms of the dimensionless parameters introduced above, dividing by $\mathcal H^2F(\tilde \bar{R})$, the independent background field equations (\ref{eq:bg00}) and (\ref{eq:bgii}) can be rewritten as
\begin{subequations}
    \begin{align}
        1-\epsilon -s_A &=\frac{a^2(\eta)\left( f(\tilde{\bar{R}})-\rho\right)}{6\mathcal{H}^2 F(\tilde{\bar{R}})},\\
        1-\epsilon-s_A+2(1-\epsilon_F)^2 &=\frac{a^2(\eta \left(f(\tilde{\bar{R}})+P \right)}{2\mathcal{H}^2 F(\tilde{\bar{R}})}. 
    \end{align}
\end{subequations}

The trace-free background equation (\ref{traceless-background}) can also be written as
\begin{equation}
    \epsilon+s_A-2\epsilon_F+\epsilon_F^2=\frac{a^2(\rho+P)}{4\mathcal H^2F(\tilde{\bar{R}})}.
    \label{Trace-Parameters}
\end{equation}
This relation establishes a direct connection between the background expansion, the evolution of the Weyl vector and the matter content of the Universe. In particular, it shows that the contribution of Weyl non-metricity to the background dynamics is encoded in the combination $s_A-2\epsilon_F+\epsilon_F^2$.

The background equations admit vacuum configurations, with \(\rho=P=0\), as well as configurations with a cosmological constant-like matter component, for which \(P=-\rho\). In both cases, the trace-free background equation reduces to $\epsilon=-s_A+2\epsilon_F-\epsilon_F^2$. The condition for accelerated expansion therefore becomes $s_A>-(1-\epsilon_F)^2$. Although these configurations provide interesting exact backgrounds within the present framework, their detailed investigation would require a separate analysis, which is beyond the scope of the present work. Instead, we focus on the quasi-de Sitter inflationary regime, characterized by the slow-roll condition \(|\epsilon|\ll1\), and investigate its implications for the background evolution and cosmological perturbations.

For the quasi-de Sitter regime, characterized by the slow-roll condition \(|\epsilon|\ll1\), Equation (\ref{epsilon-Weylparameters}) implies
\begin{equation}
    \left|
\frac{a^2(\rho+P)}{4\mathcal H^2F(\tilde{\bar R})}
-s_A+2\epsilon_F-\epsilon_F^2
\right|\ll1.
\end{equation}
This condition shows that slow-roll inflation does not necessarily require both Weyl related parameters \(s_A\) and \(\epsilon_F\) to be individually small. Instead, it constrains the combination of these parameters together with the normalized matter contribution. Consequently, a quasi-de Sitter background may be sustained even when the Weyl sector provides a non-negligible contribution to the background dynamics.\\

If the normalized matter contribution is additionally assumed to be negligible, namely,
\begin{equation}
    \left|
\frac{a^2(\rho+P)}{4\mathcal H^2F(\tilde{\bar R})}
\right|\ll1,
\end{equation}
the slow-roll condition further reduces to
\begin{equation}
    s_A\simeq2\epsilon_F-\epsilon_F^2.
    \label{epsilon-Weylparameters}
\end{equation}
Combining this relation with the relation between the Weyl-related parameters given in Equation (\ref{sA-relation}), we obtain an approximate differential equation governing the evolution of $\epsilon_F$:
\begin{equation}
    \frac{\mathrm{d} \epsilon_F}{\mathrm{d} N}-\epsilon_F(1+\epsilon -\epsilon_F)\simeq0.\label{Epsilon_F}
\end{equation}
It is worth emphasizing that the slow-roll condition \(|\epsilon|\ll 1\), by itself, is not sufficient to determine the evolution of \(\epsilon_F\), which also depends on the relative contribution of the Weyl sector. In particular, Equation (\cite{Epsilon_F}) admits different evolutionary regimes depending on the relative magnitude of the parameters involved.

A particular regime can be identified by additionally assuming $|\epsilon|$ is smaller than $|\epsilon_F|$. In this case, contribution proportional to $\epsilon$ in Equation (\ref{Epsilon_F}) can be neglected, and the evolution equation approximately reduces to $\frac{\mathrm{d}\epsilon_F}{\mathrm{d}N}\simeq \epsilon_F(1-\epsilon_F)$. This equation can be integrated analytically, yielding
\begin{equation}
    \epsilon_F(N)\simeq \frac{1}{1+C e^{-N}},\label{3.21}
\end{equation}
where $C$ is an integration constant. For positive initial values of \(\epsilon_F\), the solution evolves towards \(\epsilon_F=1\) as the number of e-folds increases, approaching this value from below for \(0<\epsilon_F<1\), and from above for \(\epsilon_F>1\). Since $\epsilon_F=A/\mathcal H$, this corresponds to an asymptotic configuration in which \(A\simeq\mathcal H\).

This result illustrates a particular quasi-de Sitter regime in which the Weyl contribution dynamically approaches the configuration $A=\mathcal H$. However, this behavior relies on the additional assumption that $|\epsilon|$ is smaller than $ |\epsilon_F|$, together with the negligible normalized matter contribution, and is therefore not implied by the slow-roll condition alone.\\

We now focus on the inflationary regime in which the Weyl sector evolves slowly and its contribution to the background dynamics remains small. In particular, we assume that the dimensionless parameters associated with the Weyl vector and the evolution of the function $F(\tilde{\bar R})$ satisfy
\begin{equation}
    |s_A|\ll1,\qquad |\epsilon_F|\ll1,
\end{equation}
together with the usual slow-roll condition \(|\epsilon|\ll1\). Under these assumptions, the trace-free background equation (\ref{Trace-Parameters}) immediately implies that the normalized matter contribution is also negligible: $\left|\frac{a^2(\rho+P)}{4\mathcal H^2F(\bar R)}\right|\ll1$.
Thus, in this regime, the suppression of the matter contribution follows from the slow evolution and small amplitude of the Weyl sector, rather than being imposed as an independent assumption. This provides a natural quasi-de Sitter regime in which the background dynamics approaches the corresponding GR behavior.\\

It is useful to distinguish two different regimes in which the normalized matter contribution, $\left|\frac{a^2(\rho+P)}{4\mathcal H^2F(\bar R)}\right|$, is negligible. 

In the first regime, we directly assume $\left|\frac{a^2(\rho+P)}{4\mathcal H^2F(\bar R)}\right|\ll1$, without imposing any particular restrictions on the magnitudes or time evolution of the Weyl related parameters \(s_A\) and \(\epsilon_F\) (\emph{first inflationary regime}). Thus, these parameters are not required to be small and may, in principle, be of order unity.

In the second regime, we impose the usual slow-roll condition \(|\epsilon|\ll1\), together with the additional conditions \(|s_A|\ll1\) and \(|\epsilon_F|\ll1\) (\emph{second inflationary regime}). In this case, Equation (\ref{Trace-Parameters}) also implies $\left|\frac{a^2(\rho+P)}{4\mathcal H^2F(\bar R)}\right|\ll1$.

The two regimes therefore lead to the same suppression of the normalized matter contribution, but rely on different physical assumptions. In the first, this suppression is imposed directly, whereas in the second it follows from the slow-roll conditions and the assumed smallness of the Weyl related parameters.\\

Finally, we consider the generalized scalar curvature, which plays a central role in the gravitational dynamics through the function $f(\bar R)$. Using the background expression in Equation (\ref{eq:generalized_curvature}), together with the dimensionless parameters introduced above, the scalar curvature can be written as
\begin{equation}
    a^2(\eta)\tilde{\bar{R}} = 6\mathcal H^2 \left( 2-\epsilon-s_A-2\epsilon_F+\epsilon_F^2\right).
\end{equation}

This expression makes explicit the dependence of the generalized scalar curvature on the cosmological expansion and on the Weyl-related parameters. In particular, the first scenario allows us to simplify the above expression to
\begin{equation}
    a^2(\eta) \tilde{\bar{R}} = 12\mathcal H^2(1-\epsilon_F)^2.
\end{equation}
Thus,  the dimensionless generalized scalar curvature is directly determined by the relative contribution of the background Weyl vector to the conformal Hubble parameter.

In the second scenario, the generalized scalar curvature therefore reduces, at leading order, to 
\begin{equation}
    a^2(\eta)\tilde{\bar R}\simeq 12\mathcal H^2.
\end{equation}
This is precisely the leading-order result obtained in GR during slow-roll inflation.\\

The relations derived above establish the background conditions under which accelerated and quasi-de Sitter expansion can occur in the minimally coupled Weyl connection gravity framework. These results provide the basis for investigating the role of Weyl non-metricity in the evolution of cosmological perturbations.

\section{Cosmological Perturbations}\label{sec:cosmologicalperturbations}

We consider linear perturbations around a spatially flat FLRW background, performing a scalar–vector–tensor (SVT) decomposition in the metric perturbations. We choose to work in terms of the gauge-invariant Bardeen variables, which provide a convenient description of the physical perturbation degrees of freedom, and adopt the longitudinal gauge. In this parameterization, the perturbed metric can be written as
\begin{equation}
	ds^2= a^2(\eta) \left( -(1+2\Psi)\mathrm{d}\eta^2-2\hat{\Phi}^i \mathrm{d}\eta \mathrm{d}x^i +((1-2\Phi)\delta_{ij}+2\hat{E}_{ij})\mathrm{d}x^i\mathrm{d}x^j \right),
\end{equation}
where $\Psi$ and $\Phi$ denote the scalar Bardeen potentials and $\hat{\Phi}_i$ and $\hat{E}_{ij}$ describe the vector and tensor perturbations, respectively. The SVT decomposition requires the vector perturbation to be transverse, $\partial^i\hat{\Phi}i=0$, whereas the tensor perturbation is transverse and traceless,
$\partial^i\hat{E}_{ij}=0$ and $\hat{E}^i{}_i=0$.

We now consider perturbed of the Weyl vector, written as 
\begin{equation}
    A_\mu=\left(2A(\eta)+\delta A,\delta A_1,\delta A_2,\delta A_3\right). 
\end{equation}
Following the SVT decomposition, the spatial components can be written as $\delta A_i=\partial_i\Sigma+\hat{\Sigma}_i$, where $\partial^i\hat{\Sigma}_i=0$. Thus, the perturbation of the Weyl vector contains a scalar sector, described by $\delta A$ and $\Sigma$, and a transverse vector sector, $\hat{\Sigma}^i$.

Hereafter, all perturbed quantities are understood to depend on $(\eta,\mathbf{x})$. The quantities and relations required for the derivations presented below are collected in Appendix \ref{Quantities}.\\

In the same approach adopted in the background analysis, we aim to assess the impact of Weyl non-metricity on cosmological perturbations. We therefore consider a minimally coupled matter sector. 

Starting from constraint (\ref{NMCWG-constraint-eqs}), in the perturbative regime we have the relation 
\begin{equation}
    \partial_\lambda (\delta F(\bar{R})) = -\delta A_\lambda F(\tilde{\bar{R}})-A_\lambda\delta  F(\bar{R}),
    \label{perturbed-constraint}
\end{equation}
where $\delta  F(\bar{R})$ is such that $F(\bar{R})=F(\tilde{\bar{R}})+\delta F(\bar{R})$. Thus, the $i$ equations are such that
\begin{equation}
    \partial_i(\delta F(\bar{R}))=-\delta A_i F(\tilde{\bar{R}}).
\end{equation}

Using the previous relation and the SVT decomposition, we find that the transverse vector component of the Weyl vector must vanish,
\begin{equation}
    \hat{\Sigma}_i=0. 
\end{equation}
Therefore, the Weyl vector does not introduce an independent vector perturbation. The remaining scalar perturbation is constrained by $\partial_i(\delta F(\bar{R}))=-\partial_i \Sigma F(\tilde{\bar{R}})$, or, equivalently, 
\begin{equation}
    \delta F(\bar{R})=-\Sigma F(\tilde{\bar{R}}), 
    \label{EQ-Constr-Perturb}
\end{equation}
up to a spatially homogeneous integration function.

Using the temporal component of the perturbed constraint equation (\ref{NMCWG-constraint-eqs}) together with the background constraint (\ref{Constraint-Backg}) and the relation above, we obtain
\begin{equation}
    \Sigma'=\delta A.\\
    \label{relation-Sigma-deltaA}
\end{equation}

We now turn to the perturbation of the field equations. Expanding the field equations (\ref{NMCWG-field-eqs}) to first order around the FLRW background, and using the perturbed constraint (\ref{EQ-Constr-Perturb}) together with $\delta f(\bar{R})=F(\tilde{\bar{R}}) \delta \bar{R}$, we obtain
\begin{equation}
    \left( \delta \bar{R}_{(\mu\nu)}-\Sigma \tilde{\bar{R}}_{\mu\nu}-\frac{1}{2}\tilde{g}_{\mu\nu}\delta \bar{R} \right) F(\tilde{\bar{R}})-\frac{1}{2}\delta g_{\mu\nu} f(\tilde{\bar{R}})=\frac{1}{2}\delta T_{\mu\nu}. 
    \label{Perturbed-field-equations}
\end{equation}

For completeness, we also decompose the perturbations of the energy-momentum tensor according to the SVT decomposition. The perturbed energy-momentum tensor is written as
\begin{equation}
    \delta T^0{}_0=-\delta\rho,
\qquad
\delta T^0{}_i=(\rho+P)v_i,
\qquad
\delta T^i{}_j=\delta P\delta^i{}_j+\Pi^i{}_j.
\end{equation}
The velocity perturbation is decomposed into scalar and transverse vector parts, $v_i=\partial_i v+\hat v_i$, with $\partial^i\hat v_i=0$. The anisotropic stress is decomposed into scalar, vector, and tensor parts, ${\Pi_{ij}=\left( \partial_i \partial_j-\frac{1}{3}\delta_{ij}\nabla^2 \right)\Pi+\partial_{(i}\hat{\Pi}_{j)}+\hat{\Pi}_{ij}}$, where $\partial^i\hat{\Pi}_i=0$, $\hat{\Pi}^i{}_i=0$, and $\partial^i \hat{\Pi}_{ij}=0$.\\

To obtain the equations governing the different perturbation sectors, we use the background field equations to eliminate $f(\tilde{\bar{R}})$ from (\ref{Perturbed-field-equations}), together with the constraint relations derived above, in particular (\ref{relation-Sigma-deltaA}), and the expressions collected in Appendix \ref{Quantities}.\\

\paragraph{Scalar Perturbations:\\}\leavevmode

For the scalar sector, we consider the $(00)$, $(0i)$, off-diagonal spatial $(i\neq j)$ , and diagonal spatial $(ii)$ components of the perturbed field equations. After transforming to Fourier space, where $\partial_i\rightarrow ik_i$ and $\nabla^2\rightarrow-k^2$, with $k^2\equiv\delta^{ij}k_i k_j$, these equations take the form
\begin{subequations}
\begin{align}
&\Big(2k^2(2\Phi+\Sigma)+12\left(\mathcal{H}-A\right)\Phi'-6\left(\mathcal{H}'-A'\right)\Sigma +6\left(\mathcal{H}-A\right)\delta A+12\left(\mathcal{H}-A\right)^2\Psi \Big)F(\tilde{\bar{R}})=\nonumber\\
& =-a^2(\eta)\delta \rho, \label{Perturbed-eq1}\\
&\left( 4\Phi'+2\delta A+2\left(\mathcal{H}-A\right)(2\Psi-\Sigma) \right)F(\bar{R}) = -a^2(\eta)(\rho+P)v, \label{Perturbed-eq2} \\
&2(\Phi-\Psi+\Sigma)F(\bar{R})=a^2(\eta)\Pi,\label{Perturbed-eq3}\\
&\Bigg( \frac{4}{3}k^2(\Phi-\Psi+\Sigma)+ 4\Phi''+2\delta A' +2\left(\mathcal{H}-A\right)
\left(2\Psi'+4\Phi'+\delta A\right) +2\left(\mathcal{H}'-A'\right) \left(4\Psi-\Sigma\right)+\nonumber\\
&+4\left(\mathcal{H}-A\right)^2 \left(\Psi-\Sigma\right) \Bigg)F(\tilde{\bar{R}}) = a^2(\eta)\delta P. \label{Perturbed-eq4}
\end{align}
\label{Perturbed-Eqs-scalar}
\end{subequations}
We note that $\delta A$ has the same dimensions as $A$ and $\mathcal H$, whereas $\Sigma$ has the same dimensions as the scalar metric perturbations $\Phi$ and $\Psi$.\\

Considering the vanishing anisotropic stress limit, with $\Pi=0$, the Equation (\ref{Perturbed-eq3}) gives the relation 
\begin{equation}
    \Psi=\Phi+\Sigma.
    \label{Rel-Psi}
\end{equation}
Using the relation (\ref{EQ-Constr-Perturb}), one can find
\begin{equation}
    \Phi-\Psi=\frac{\delta F(\bar{R})}{F(\tilde{\bar{R}})}.
\end{equation}
Unlike in GR, the absence of anisotropic stress does not necessarily imply equality between the two metric potentials. In this framework, their difference is directly related to the perturbation of the function \(F(\bar R)\), reflecting the contribution of Weyl non-metricity to the scalar perturbation sector.

In the absence of scalar anisotropic stress, the scalar perturbation equations simplify considerably. Using the relations (\ref{relation-Sigma-deltaA}) and (\ref{Rel-Psi}), the field equation for the scalar perturbations (\ref{Perturbed-Eqs-scalar}) can be written as 
\begin{subequations}
\begin{align}
    &\Big( 2k^2 (2\Phi+\Sigma)+12(\mathcal{H}-A)\left(\Phi'+(\mathcal{H}-A)\Phi \right)+6(\mathcal{H}-A)\delta A-6(\mathcal{H}'-A'-2(\mathcal{H}-A)^2)\Sigma \Big) F(\tilde{\bar{R}})=\nonumber\\
    &=-a^2(\eta) \delta \rho,\label{eq4.13}\\
    &\Big( 4\Phi'+4(\mathcal{H}-A)\Phi+2\delta A+2(\mathcal{H}-A)\Sigma \Big) F(\tilde{\bar{R}})=-a^2(\eta)(\rho+P)v,\\
    &\Big( 4\Phi''+12(\mathcal{H}-A)\Phi'+4(2(\mathcal{H}'-A')+(\mathcal{H}-A)^2)\Phi +2\delta A'+6(\mathcal{H}-A)\delta A+6(\mathcal{H}'-A')\Sigma \Big)F(\tilde{\bar{R}})=\nonumber\\ 
    &=a^2(\eta) \delta P.
\end{align}
\label{eq-Pizero}
\end{subequations}

A particularly interesting configuration corresponds to \(A=\mathcal H\). Assuming this relation holds throughout the background evolution, the scalar perturbation equations simplify considerably, reducing to
\begin{subequations}
    \begin{align}
    &2k^2(2\Phi+\Sigma)F(\tilde{\bar R})=-a^2(\eta)\delta\rho,\\
    &(4\Phi'+2\delta A)F(\tilde{\bar R})=-a^2(\eta)(\rho+P)v,\\
    &(4\Phi''+2\delta A')F(\tilde{\bar R})=a^2(\eta)\delta P.
    \end{align}
\end{subequations}
This configuration illustrates how the Weyl connection modifies the structure of scalar perturbations, even when the effective conformal expansion rate associated with the Weyl vector coincides with the background conformal Hubble parameter.\\

\paragraph{Vector Perturbations:\\}\leavevmode

The vector sector follows from the transverse part of the (0i) and (ij) components. Since the transverse perturbation of the Weyl vector vanishes, $\hat{\Sigma}_i=0$, the vector equations reduce to
\begin{subequations}
\begin{align}
    &k^2 \hat{\Phi}_i F(\tilde{\bar{R}})=a^2(\eta)(\rho+P)\hat{v}_i,\\
    &2\left( \hat{\Phi}_i'+2\left( \mathcal{H}-A \right)\hat{\Phi}_i \right)F(\tilde{\bar{R}})=a^2(\eta)\hat{\Pi}_i \label{eqn:vectorpert}. 
\end{align}
\end{subequations}

The above equations show that vector perturbations are non-propagating degrees of freedom, being instead determined by the matter sources. In particular, the second equation relates the evolution of the vector metric perturbation to the matter anisotropic stress. This describes a first-order frame-dragging effect, which may be associated with matter vorticity.\\

In the absence of vector anisotropic stress, $\hat{\Pi}_i=0$, the evolution equation admits the solution
\begin{equation}
    \hat{\Phi}_i\propto \frac{1}{a^2(\eta)}\text{exp}\left(2\int^\eta A(\eta') d\eta'\right). 
\end{equation}
This expression makes explicit how the Weyl-vector contribution modifies the standard damping of vector perturbations in GR. In particular, for $A<0$, the vector perturbations decay faster than in GR, whereas for $0<A<\mathcal{H}$, it partially counteracts the usual decay. When $A=\mathcal{H}$, the two contributions exactly balance, resulting in a constant mode. Finally, for $A>\mathcal{H}$, the vector perturbations grow with time, potentially leading to an enhancement of cosmological frame-dragging and raising the possibility of instabilities.

An alternative perspective can be obtained by using the background constraint equation, Equation~(\ref{Constraint-Backg}), which allows the solution to be recast as
\begin{equation}
    \hat{\Phi}_i\propto \frac{1}{a^2(\eta)F(\tilde{\bar{R}})}.
\end{equation}

We can introduce an effective vector scale factor, $a_V$, such that $\frac{a'_V}{a_V}=\mathcal{H}-A$. With this definition, the vector perturbation equation (\ref{eqn:vectorpert}) can be rewritten as
\begin{equation}
    \hat{\Phi}_i'+2\frac{a'_V}{a_V}\hat{\Phi}_i=\frac{a^2(\eta)}{2F(\tilde{\bar{R}})}\hat{\Pi}_i.
\end{equation}
This formulation highlights the role of \(F(\tilde{\bar{R}})\) as an effective gravitational coupling in the vector sector. In particular, \(F(\tilde{\bar{R}})\) must remain non-vanishing and finite for the evolution equation to be well-defined, while its positivity is associated with the physical viability and stability of the gravitational sector.\\

\paragraph{Tensor Perturbations:\\}\leavevmode

The tensor sector is obtained from the transverse and traceless part of the spatial \((ij)\) components of the perturbed field equations. Using the relations derived above, we obtain
\begin{equation}
    2\left(\hat{E}_{ij}''+2\left( \mathcal{H}- A \right)\hat{E}_{ij}'+k^2\hat{E}_{ij} \right)F(\tilde{\bar{R}})=a^2(\eta)\hat{\Pi}_{ij}. 
    \label{4.18}
\end{equation}

In the absence of tensor anisotropic stress, \(\hat\Pi_{ij}=0\), the equation becomes homogeneous. The coefficient of the \(k^2\) term is unity, indicating that gravitational waves propagate at the speed of light, \(c_T^2=1\). Thus, within this framework, the Weyl connection does not modify the propagation speed of tensor perturbations, but affects their evolution through the additional contribution to the friction term, \(2(\mathcal H-A)\).

In particular, assuming an expanding background, the sign and magnitude of \(A\) determine the effective damping of tensor modes. For \(A<0\), the friction term is larger than in GR, leading to a faster decay of the tensor amplitude. Conversely, for \(0<A<\mathcal H\), the damping is reduced. When \(A=\mathcal H\), the effective friction vanishes, whereas for \(A>\mathcal H\), the friction term becomes negative and the tensor amplitude can grow. This growth reflects an amplification of the tensor modes and can lead to eventual instabilities.

To further characterize the evolution of tensor perturbations, it is useful to introduce an effective tensor scale factor, \(a_T\), defined through $\frac{a_T'}{a_T}=\mathcal H-A$. Integrating this relation gives
\begin{equation}
    a_T(\eta)=a(\eta)\exp\left(-\int^\eta A(\eta')\,d\eta'\right).\label{aT}
\end{equation}
The homogeneous tensor equation can therefore be expressed as
\begin{equation}
    \hat E_{ij}''+2\frac{a_T'}{a_T}\hat E_{ij}'+k^2\hat E_{ij}=0.
\end{equation}
This form makes explicit the role of the Weyl connection in the evolution of gravitational waves, since its contribution can be incorporated into an effective scale factor governing the damping of tensor perturbations.\\

In the superhorizon regime, when $k^2 \ll \mathcal{H}$ \((k^2\rightarrow 0)\), the tensor equation admits the general solution
\begin{equation}
    \hat E_{ij}(\eta)=C_{ij}^{(1)}
+C_{ij}^{(2)}\int^\eta\frac{d\eta'}{a_T^2(\eta')},
\end{equation}
where \(C_{ij}^{(1)}\) and \(C_{ij}^{(2)}\) are integration constants. This general solution consists of two linearly independent modes. The first is a constant mode, whereas the second is a time-dependent mode whose evolution is determined by the effective scale factor $a_T$. In particular, the Weyl connection modifies the evolution of this second mode through its contribution to the effective friction term.\\

In the subhorizon regime, we consider the more general Wentzel--Kramers--Brillouin (WKB) limit in which the tensor oscillation frequency is much larger than the characteristic time variation scales of the background quantities ($k^2 \gg \left|\frac{a_T''}{a_T}\right|$). To study this regime, we introduce the rescaled tensor variable \(u_{ij}=a_T\hat E_{ij}\). The homogeneous tensor equation then becomes
\begin{equation}
    u_{ij}''+\left(k^2-\frac{a_T''}{a_T}\right)u_{ij}=0.
\end{equation}
This equation describes an oscillator with an effective time-dependent frequency, $\omega_k^2(\eta)=k^2-\frac{a_T''}{a_T}$. In the limit \(k^2\gg |a_T''/a_T|\), together with the condition that the effective frequency varies slowly over an oscillation period, we have \(\omega_k\simeq k\). The equation consequently reduces to
\begin{equation}
    u_{ij}''+k^2u_{ij}\simeq0,
\end{equation}
whose oscillatory solution is given by $u_{ij}\simeq C_{ij}^{(+)}e^{ik\eta}+C_{ij}^{(-)}e^{-ik\eta}$. Returning to the original tensor variable, we obtain
\begin{equation}
    \hat E_{ij}\simeq\frac{1}{a_T}
\left(C_{ij}^{(+)}e^{ik\eta}
+C_{ij}^{(-)}e^{-ik\eta}\right).
\end{equation}
Using the definition of \(a_T\) (\ref{aT}), this expression can equivalently be written as
\begin{equation}
    \hat E_{ij}\simeq\frac{1}{a} \exp\left(\int^\eta A(\eta')\,d\eta'\right) \left(C_{ij}^{(+)}e^{ik\eta} +C_{ij}^{(-)}e^{-ik\eta}\right).
\end{equation}
The amplitude of the tensor modes is therefore proportional to \(a^{-1}\exp(\int A\,d\eta)\), showing that the Weyl connection introduces an additional contribution to their damping. Depending on the behavior of \(A\), this contribution may either enhance or suppress the amplitude decay relative to GR.\\

The simplest second order action that gives the exact tensor modes of the Equation (\ref{4.18}) is given by
\begin{equation}
     S_T=\frac{1}{8}\int d\eta d^3xa^2(\eta)M_*^2(\eta)\left[E_{ij}'{}^2-(\partial_k\hat E_{ij})^2\right],
     \label{4.19}
\end{equation}
where \(M_*^2\) denotes the effective Planck mass squared. This action makes explicit the role of the gravitational coupling in the tensor sector, since \(M_*^2\) determines the normalization of the kinetic and gradient terms. In particular, the positivity of the tensor kinetic coefficient requires \(M_*^2>0\), ensuring the absence of ghost instabilities in this sector. We note that we can alvo derive a second order action from the initial one from the model action (\ref{NMWCG-action}).


Comparing the tensor action with the gravitational coupling appearing in the field equations, we identify
\begin{equation}
    M_*^2\propto F(\tilde{\bar R}).\label{M-FR}
\end{equation}
Consequently, the background constraint in Equation (\ref{Constraint-Backg}) determines the time evolution of the effective Planck mass. Integrating this relation, we obtain
\begin{equation}
    F(\eta)=F_0\exp\left(-2\int^\eta A(\eta')\,d\eta'\right),
\end{equation}
where \(F_0\) is an integration constant. Therefore, absorbing the constant normalization into \(M_{*0}\), the effective Planck mass evolves as
\begin{equation}
    M_*(\eta)=M_{*0}
\exp\left(-\int^\eta A(\eta')\,d\eta'\right).
\end{equation}
A convenient way to characterize this evolution is through the Planck mass running parameter, conventionally defined as $\alpha_M\equiv\frac{d\ln M_*^2}{d\ln a}$.  Using the relation (\ref{M-FR}), together with the background constraint, we find
\begin{equation}
    \alpha_M
=\frac{F'(\tilde{\bar R})}{\mathcal H F(\tilde{\bar R})}
=-2\frac{A}{\mathcal H}
=-2\epsilon_F.
\end{equation}
This relation shows that the temporal component of the Weyl vector directly determines the running of the effective Planck mass. Moreover, the condition \(F(\tilde{\bar R})>0\) ensures the correct sign of the tensor kinetic term and is therefore required to avoid ghost instabilities in the tensor sector.\\

Finally, the tensor equation can be expressed in terms of a canonically normalized variable through a Mukhanov--Sasaki-like  transformation. Introducing $v_{ij}=\frac{M_{*0}}{2}a_T \hat{E}_{ij}$ and decomposing the tensor perturbations into their two independent polarizations, \(v_\lambda\), with \(\lambda\in\{+,\times\}\), their evolution equation becomes
\begin{equation}
    v_{\lambda}''+\left(k^2-\frac{a_T''}{a_T}\right)v_{\lambda}=0,\label{4.20}
\end{equation}
This formulation provides a convenient description of the tensor dynamics in terms of a canonically normalized variable, with the effects of the Weyl connection encoded in the effective tensor scale factor. 

Unlike in the purely metric formulation, where the function $f_1(R)$ also contributes to the effective mass term of tensor perturbations \cite{Gomes:2018gws}, the present model predicts tensor modes propagating at the speed of light. This result follows from the form of the tensor perturbation equation, in which the Weyl connection modifies the effective friction term but leaves the propagation speed unchanged.

Moreover, the luminous electromagnetic and gravitational distances no longer coincide, as
\begin{equation}
    d_L^{GW}(z)=d_L^{EM}(z)e^{-\int A d\eta},
\end{equation}
where $z$ is the redshift. Thus, a non-vanishing Weyl contribution can lead to a redshift dependent deviation between the two luminosity distances.

The comparison between gravitational wave and electromagnetic luminosity distances, for instance through observations of standard sirens with identified electromagnetic counterparts, can therefore provide an independent test of the Weyl connection framework.\\

\paragraph{Conservation Law:\\}\leavevmode

In the minimally coupled case considered throughout this chapter, the energy–momentum tensor is covariantly conserved, as follows from Equation (\ref{nonconserveq}). Expanding this conservation equation to first order in the cosmological perturbations and separating the scalar and vector contributions, we obtain the following equations in Fourier space:
\begin{subequations}
\begin{align}
&\delta\rho'-3(\rho+P)\Phi'- k^2 (\rho+P)v+3\mathcal{H}(\delta\rho+\delta P) = 0, \label{Continuity}\\
&-\frac{2}{3}k^2\Pi+\left((\rho+P)v\right)'+\delta P+(\rho+P)\left(4\mathcal{H}v+\Psi\right) = 0,\label{Euler-Eq}\\
&-\frac{1}{2}k^2\hat{\Pi}^i+\left( (\rho+P)\hat{v}^i \right)'+4\mathcal{H}(\rho+P)\hat{v}^i=0
\end{align}
\end{subequations}
These equations describe the conservation of energy and momentum for scalar perturbations, together with the vector part of the perturbed momentum conservation equation. It is worth noting that, in the minimally coupled case, the perturbed conservation equations retain the same form as in GR, with no explicit contributions from the Weyl vector or its perturbations. Thus, although the Weyl geometry modifies the gravitational field equations and their response to matter sources, it does not introduce additional terms into the conservation equations of the energy–momentum tensor.

\section{Cosmological Perturbations during Inflation}

Having established the background conditions for inflation and derived the corresponding cosmological perturbation equations, we now investigate the evolution of scalar, vector and tensor perturbations during the inflationary regime. We focus on how the Weyl connection affects the dynamics of the scalar metric potentials and their relation to matter perturbations, using the background solutions obtained in the previous chapter.\\

\paragraph{Scalar Perturbations during Inflation:\\}\leavevmode

We now turn to the scalar perturbation sector and investigate its dynamics during inflation. Using the perturbation equations expressed in terms of the dimensionless background parameters $\epsilon$, $\epsilon_F$, and $s_A$, and retaining the leading-order contributions in the slow-roll approximation, Equations (\ref{eq-Pizero}) can be recast into the following simplified form:
\begin{subequations}
    \begin{align}
        & k^2(2\Phi+\Sigma)+3\mathcal{H}(1-\epsilon_F)\left( 2\Phi'+\Sigma'\right)+3\mathcal{H}^2(1-\epsilon_F)^2(2\Phi+\Sigma) \simeq -\frac{a^2(\eta)\delta \rho}{2F(\tilde{\bar{R}})}, \label{eq5.1a}\\
        &2\Phi'+\Sigma'+\mathcal{H}(1-\epsilon_F)(2\Phi+\Sigma)\simeq-\frac{a^2(\eta) q}{2F(\tilde{\bar{R}})}, \label{eq5.1b}\\
        & 2\Phi''+ \Sigma''+3\mathcal{H}(1-\epsilon_F)\left( 2\Phi'+\Sigma' \right)+3\mathcal{H}^2(1-\epsilon_F)^2(2\Phi+\Sigma) \simeq \frac{a^2(\eta)\delta P}{2F(\tilde{\bar{R}})} \label{eq5.1c},
    \end{align}
    \label{ScalarEq-Inflation}
\end{subequations}
where $q=(\rho+P)v$. Equations (\ref{ScalarEq-Inflation}) retain the dependence on the Weyl background parameter \(\epsilon_F\), without assuming it to be small, and therefore describe the first inflationary regime discussed in Section \ref{BackgroundSection}. The second regime is obtained by additionally imposing \(|\epsilon_F|\ll1\), in which case the factors \(1-\epsilon_F\) can be approximated by unity at leading order.

Combining Equations (\ref{eq5.1a}) and (\ref{eq5.1c}), it is possible to obtain the relation
\begin{equation}
    2\Phi''+\Sigma''-k^2(2\Phi+\Sigma) \simeq \frac{a^2(\eta)(\delta P+\delta \rho)}{2F(\tilde{\bar{R}})}. 
\end{equation}

A more detailed analysis of scalar perturbations is left for future work. In particular, it would be interesting to investigate their evolution and phenomenological implications within specific cosmological and inflationary models. Such a study should include the analysis of different functional forms of \(f(\bar{R})\), as well as the corresponding background solutions and their dynamical evolution during inflation and the subsequent cosmological stages. This would provide a more comprehensive understanding of the behavior of scalar perturbations and help identify potential observational signatures of the theory.



\paragraph{Vector Perturbations during Inflation:\\}\leavevmode

We now investigate the evolution of vector perturbations during the inflationary regime. As discussed in Section \ref{sec:cosmologicalperturbations}, the transverse perturbation of the Weyl vector vanishes, $\hat{\Sigma}_i=0$, indicating that the Weyl connection does not introduce an independent vector degree of freedom. Nevertheless, it modifies the evolution of the vector metric perturbations through its contribution to the effective friction term.

Using the background parameter $\epsilon_F$, the vector evolution equation (\ref{eqn:vectorpert}) can be rewritten as
\begin{equation}
    \hat{\Phi}_i'
+2\mathcal H(1-\epsilon_F)\hat{\Phi}_i
=\frac{a^2(\eta)}{2F(\bar R)}\hat{\Pi}_i.
\end{equation}
This expression makes explicit the effect of the Weyl connection on the dynamics of vector perturbations. In particular, the standard Hubble friction term is modified by the factor $1-\epsilon_F$, allowing the evolution of vector modes to differ from that predicted in GR.

In the absence of vector anisotropic stress, $\hat{\Pi}_i=0$, the homogeneous equation can be written in terms of the number of e-folds as
\begin{equation}
    \frac{\mathrm{d}\hat{\Phi}_i}{\mathrm{d}N}
+2(1-\epsilon_F)\hat{\Phi}_i=0,
\end{equation}
with solution
\begin{equation}
    \hat{\Phi}_i(N)\propto
\exp\left[-2\int(1-\epsilon_F)\,\mathrm{d}N\right].
\label{5.5}
\end{equation}

In the \emph{first inflationary regime} introduced in Section \ref{BackgroundSection}, \(\epsilon_F|\) is not assumed to be small. Consequently, the Weyl contribution can modify the damping of vector perturbations even when the background expansion is close to de Sitter. 

In a particular sub-regime of the first inflationary regime, an additional hierarchy between the parameters can be considered, namely $|\epsilon|$ smaller than $|\epsilon_F|$. Considering the solution (\ref{3.21}) and integrating the previous equation yields
\begin{equation}
    \hat\Phi_i(N)\propto(1+Ce^{-N})^2.
\end{equation}
Using \(N=\ln a\), the solution can equivalently be written as
\begin{equation}
    \hat\Phi_i(\eta)\propto
\left(1+\frac{C}{a(\eta)}\right)^2.
\end{equation}
Therefore, as the scale factor increases during inflation, the vector metric perturbation approaches a constant value. This result shows that, in this particular sub-regime, the evolution of \(\epsilon_F\) towards unity progressively suppresses the effective damping of vector perturbations. 

On the other hand, in the \emph{second inflationary regime}, where both \(|\epsilon|\ll1\) and \(|\epsilon_F|\ll1\), the leading-order evolution equation yields
\begin{equation}
    \hat{\Phi}_i\propto a^{-2}(\eta).
\end{equation}
This recovers the standard GR behavior, whereby vector perturbations decay as the inverse square of the scale factor and are therefore progressively suppressed during inflation.\\

\paragraph{Tensor Perturbations during Inflation:\\}\leavevmode

We now investigate the evolution of tensor perturbations during inflation, focusing on the superhorizon regime, where \(k^2\ll\mathcal{H}^2\). 

In the absence of tensor anisotropic stress, the tensor evolution equation (\ref{4.18}), expressed in terms of the number of e-folds \(N\), reads
\begin{equation}
    \frac{\mathrm{d}^2\hat{E}_{ij}}{\mathrm{d}N^2}
    +(3-\epsilon-2\epsilon_F)
    \frac{\mathrm{d}\hat{E}_{ij}}{\mathrm{d}N}
    +\frac{k^2}{\mathcal{H}^2}\hat{E}_{ij}=0.
\end{equation}
In the superhorizon limit and within the slow-roll approximation, \(|\epsilon|\ll1\), this equation reduces to
\begin{equation}
    \frac{\mathrm{d}^2\hat{E}_{ij}}{\mathrm{d}N^2}
    +(3-2\epsilon_F)
    \frac{\mathrm{d}\hat{E}_{ij}}{\mathrm{d}N}\simeq0.
\end{equation}
The corresponding general solution is
\begin{equation}
    \hat{E}_{ij}(N)=C_{ij}^{(1)}
    +C_{ij}^{(2)}
    \int^N 
    \exp\left[
    -3\tilde{N}
    +2\int^{\tilde{N}}\epsilon_F(n)\,\mathrm{d}n
    \right]\mathrm{d}\tilde{N},
\end{equation}
where \(C_{ij}^{(1)}\) and \(C_{ij}^{(2)}\) are integration constants. This solution contains a constant mode and a second, time-dependent mode whose evolution is determined by the Weyl background parameter \(\epsilon_F\).\\

In the \emph{first inflationary regime}, \(\epsilon_F\) is not necessarily required to be small. Therefore, the Weyl contribution can modify the damping of the time-dependent tensor mode. In particular, in the additional sub-regime where $|\epsilon|$ is smaller than $|\epsilon_F|$, the evolution of \(\epsilon_F\) is approximately given by Equation (\ref{3.21}). Substituting this expression into the superhorizon tensor equation, we obtain
\begin{equation}
    \frac{\mathrm{d}^2\hat{E}_{ij}}{\mathrm{d}N^2}
    +\left(3-\frac{2}{1+Ce^{-N}}\right)
    \frac{\mathrm{d}\hat{E}_{ij}}{\mathrm{d}N}\simeq0.
\end{equation}
Integrating this equation yields
\begin{equation}
    \hat{E}_{ij}(N)\simeq C_{ij}^{(1)}
    +C_{ij}^{(2)}
    \left(
    e^{-N}+Ce^{-2N}
    +\frac{C^2}{3}e^{-3N}
    \right),
\end{equation}
or, equivalently,
\begin{equation}
    \hat{E}_{ij}(N)\simeq C_{ij}^{(1)}
    +C_{ij}^{(2)}
    \left(
    a^{-1}(\eta)+Ca^{-2}(\eta)
    +\frac{C^2}{3}a^{-3}(\eta). 
    \right),
\end{equation}
Thus, the time-dependent tensor mode continues to decay during inflation, although at a slower rate than in the GR limit. In particular, as $\epsilon_F$ approaches unity, the coefficient of the friction term decreases from its GR value of $3$ to $1$. Consequently, the decaying mode is asymptotically proportional to $a^{-1}(\eta)$, rather than $a^{-3}(\eta)$, while the constant mode remains unchanged.\\

On the other hand, in the \emph{second inflationary regime}, where both \(|\epsilon|\ll1\) and \(|\epsilon_F|\ll1\), the leading-order superhorizon evolution equation becomes
\begin{equation}
    \frac{\mathrm{d}^2\hat{E}_{ij}}{\mathrm{d}N^2}
    +3\frac{\mathrm{d}\hat{E}_{ij}}{\mathrm{d}N}\simeq0.
\end{equation}
Its solution is
\begin{equation}
    \hat{E}_{ij}(N)\simeq C_{ij}^{(1)}
    +C_{ij}^{(2)}e^{-3N},
\end{equation}
or, equivalently,
\begin{equation}
    \hat{E}_{ij}\simeq C_{ij}^{(1)}
    +C_{ij}^{(2)}a^{-3}(\eta).
\end{equation}
This recovers the standard GR behavior during quasi-de Sitter inflation: the tensor perturbation consists of a constant mode and a decaying mode proportional to \(a^{-3}(\eta)\). Consequently, the time-dependent contribution is progressively suppressed, leaving the constant mode dominant on superhorizon scales.

It is worth emphasizing that, in both inflationary regimes, the superhorizon tensor perturbations approach a constant amplitude. The difference lies in the evolution of the decaying mode, which is modified by the Weyl contribution in the first regime and recovers the standard GR behavior in the second regime, with \(|\epsilon_F|\ll1\).

\section{Observational Signatures}

The study of cosmological perturbations provides a powerful framework for “exploring the observational consequences of modified theories of gravity. In particular, scalar metric perturbations callow us to characterize the gravitational interaction, the evolution of matter perturbations, and the propagation of photons throughout the Universe.

In this section, we investigate the phenomenological implications of the scalar metric potentials $\Phi$ and $\Psi$, based on the perturbation equations derived in the previous sections. Special attention is given to the gravitational slip parameter, the effective Newton coupling and the lensing potential (see, e.g., for their definitions \cite{Amendola_2008,Andrade_2024}).\\

\paragraph{Gravitational slip parameter:\\}\leavevmode

A useful quantity to characterize the difference between the two metric potentials is the gravitational slip parameter, defined as
\begin{equation}
\eta_{\text{slip}}(a,k)
\equiv\frac{\Phi(a,k)}{\Psi(a,k)}.
\label{eq:slip_definition}
\end{equation}
Using the relation (\ref{Rel-Psi}), the gravitational slip parameter can be determined as 
\begin{equation}
    \eta_\text{slip}=1-\frac{\Sigma}{\Psi}. 
\end{equation}
In GR, in the absence of anisotropic stress, $\Phi=\Psi$, and therefore $\eta_{\mathrm{slip}}=1$. In the present framework, deviations from unity may arise due to
the perturbation $\frac{\Sigma}{\Psi}=-\frac{\delta F(\bar{R})}{F(\tilde{\bar{R}}) \Psi}$.

If we, additionally, consider the relation $\Sigma=\gamma(a,k)\Psi$, the previous expression can takes the form
\begin{equation}
    \eta_\text{slip}=1-\gamma(a,k). 
\end{equation}
The dependence of $\eta_{\mathrm{slip}}$ on the scale factor and the comoving wave number can be used to investigate the evolution and scale dependence of the modified gravitational interaction.\\

\paragraph{Weyl Potential: \\} \leavevmode

The propagation of photons is sensitive to the combination of the two scalar metric potentials. In particular, the Weyl potential is defined as
\begin{equation}
\Phi_{\mathrm W}
\equiv\frac{\Phi+\Psi}{2}.
\label{eq:weyl_definition}
\end{equation}
Using the relation between the metric potentials (\ref{Rel-Psi}), this quantity can be expressed as
\begin{equation}
    \Phi_{\mathrm W}=\Phi+\frac{\Sigma}{2}.
    \label{6.1}
\end{equation}
This quantity determines the deflection of light by cosmological structures and is therefore directly relevant for weak gravitational lensing, cosmic shear, and CMB lensing observations.\\

\subsection{Sub-Horizon Regime}

Considering sub-horizon scales, \(k^2\gg\mathcal H\) and the quasi-static approximation, characterized by $\frac{\partial}{\partial\eta}\sim \mathcal{H}\sim A$, the leading-order part of Equation (\ref{Perturbed-eq1}) becomes
\begin{equation}
    k^2(2\Phi+\Sigma)
\simeq-\frac{a^2(\eta)\delta\rho}{2F(\tilde{\bar R})}. 
\end{equation}
If we consider the absence of scalar anisotropic stress, the relation $\Sigma=\Psi-\Phi$, transform the previous relation in
\begin{equation}
        k^2(\Psi+\Phi)
\simeq-\frac{a^2(\eta)\delta\rho}{2F(\tilde{\bar R})}. 
\label{SubH-Static}
\end{equation}

\paragraph{Effective lensing parameter:\\} \leavevmode

It can be convenient to introduce a phenomenological function $\Sigma_{\mathrm{lens}}(a,k)$ through the modified Poisson equation: 
\begin{equation}
-k^2(\Phi+\Psi)
=
\frac{1}{2} a^2(\eta)\rho\Delta
\Sigma_{\mathrm{lens}}(a,k),
\label{eq:lensing_poisson}
\end{equation}
where $\Delta=\delta \rho/\rho$ is the comoving matter density perturbation.\\

Comparing the Equation (\ref{SubH-Static}) with the previous relation it is easy to see that the Lensing parameter should be 
\begin{equation}
    \Sigma_{\mathrm{lens}}(a,\kappa)=\Sigma_{\mathrm{lens}}(a)=\frac{1}{F(\tilde{\bar R})}. 
\end{equation}
The effective lensing parameter is therefore directly related to the background gravitational function $F(\tilde{\bar{R}})$ in this approximation.
This result is particularly relevant for investigating the observational signatures of the
theory through weak gravitational lensing and CMB lensing.\\

\paragraph{Effective Newton coupling:\\}\leavevmode

The effective Newton coupling is conventionally defined by
\begin{equation}
-k^2\Psi
=
\frac{1}{4} a^2(\eta)\mu(a,k)\rho\Delta.
\label{eq:mu_definition}
\end{equation}
Using the relation (\ref{Rel-Psi}), in the sense that $\frac{\Psi}{\Phi+\Psi}=\frac{2\phi+\Sigma}{2\Phi+\Sigma}$, in the Equation (\ref{SubH-Static}) yield 
\begin{equation}
\mu(a,k)
\simeq
\frac{2(\Phi+\Sigma)}{(2\Phi+\Sigma)F(\tilde{\bar{R}})}.
\label{eq:mu_result}
\end{equation}

\section{ Generalized Layzer--Irvine Equation}

The Layzer–-Irvine equation describes the evolution of the kinetic and potential energies of a system of non-relativistic particles in an expanding universe. In GR, it provides the cosmological energy equation governing the evolution of peculiar motions and gravitational clustering. In the present framework, the Weyl connection modifies the gravitational field equations and, consequently, the effective gravitational interaction between matter sources. The aim of this section is to derive the corresponding generalized Layzer--Irvine equation for \(f(\bar R)\) Weyl connection gravity. 

We now consider a pressureless matter component, for which
\begin{equation}
    P=0,\qquad \delta P=0,\qquad \Pi=0.
\end{equation}

Under these considerations, assuming the sub-horizon scales and the quasi-static approximation, the continuity equation (\ref{Continuity}) takes the form
\begin{equation}
    \delta \rho '+3\mathcal{H}\delta \rho +\nabla^2(\rho v)\simeq0.
\end{equation}
Introducing the peculiar velocity
\begin{equation}
\bm u=\bm\nabla v,
\end{equation}
and transforming to real space, we obtain
\begin{equation}
\delta\rho'
+3\mathcal H\delta\rho
+\rho\nabla\cdot\bm u\simeq0.
\label{eq:continuity_real}
\end{equation}

We define the background comoving density
\begin{equation}
\rho_c\equiv a^3(\eta)\rho.
\end{equation}
Using the background continuity equation ($\rho'=-3\mathcal{H}\rho$), it is easy to verify that $\rho_c'=0$. 

Similarly, defining
\begin{equation}
\delta\rho_c\equiv a^3(\eta)\delta\rho,
\end{equation}
its derivative is $ \delta\rho_c' = a^3(\eta)\left(\delta\rho'+3\mathcal H\delta\rho\right)$. Substituting equation \eqref{eq:continuity_real}, the continuity equation in terms of comoving densities is
\begin{equation}
\delta\rho_c' \simeq -\rho_c \nabla\cdot\bm u.
\label{eq:continuity_comoving}
\end{equation}

The linear momentum conservation equation (\ref{Euler-Eq}), for pressureless matter without anisotropic stress, can be written as 
\begin{equation}
v'+\mathcal Hv+\Psi=0.
\end{equation}
Taking the spatial gradient gives the Euler equation for the peculiar velocity:
\begin{equation}
    \bm u'+\mathcal H\bm u=-\bm\nabla\Psi.
    \label{eq:euler}
\end{equation}

In the quasi-static, sub-horizon approximation, the modified gravitational field equation is given in Equation (\ref{SubH-Static}), which we can rewrite as 
\begin{equation}
    \nabla^2 (\Psi+\Phi)\simeq \frac{\delta \rho_c}{2a(\eta) F(\tilde{\bar R})}. 
\end{equation}

Considering the gravitational slip relation (\ref{eq:slip_definition}), $\Phi(\eta,\mathbf{x})=\eta_\text{slip}(\eta,\mathbf{x}) \Psi(\eta,\mathbf{x})$. In this assume, we will consider $\eta_\text{slip}(\eta,\mathbf{x})\simeq \eta_\text{slip}(\eta)$. Consequently,
\begin{equation}
    \nabla^2 \Psi\simeq\frac{\delta \rho_c}{2a(\eta)(\eta_\text{slip}+1)F(\tilde{\bar{R}})}. 
    \label{eq:poisson_C}
\end{equation}
This is the effective Poisson equation for the potential $\Psi$, which determines the gravitational force acting on matter. For convenience, we will denote $C(\eta)= 2(\eta_\text{slip}+1)F(\tilde{\bar{R}})$.

The assumption that $\eta_\text{slip}$ depends only on time implies that the ratio between the two gravitational potentials is independent of the Fourier wavenumber within the range of sub-horizon scales considered. It should therefore be regarded as a phenomenological simplification rather than a general property of modified gravity theories.\\

\paragraph{Kinetic energy and its evolution:\\}\leavevmode

The kinetic energy of the matter fluid is defined by
\begin{equation}
K=
\frac{1}{2}
\int \, \rho\,u^2 \, \mathrm{d}V_{\rm phys}.
\end{equation}
Since $dV_{\rm phys}=a^3(\eta)\mathrm{d}^3x$, we obtain
\begin{equation}
K=\frac12\int \,\rho_c u^2 \, \mathrm{d}^3x.
\label{eq:kinetic}
\end{equation}

Differentiating with respect to conformal time and using $\rho_c'=0$,
\begin{equation}
K'
=
\int \,\rho_c\bm u\cdot\bm u'\, \mathrm{d}^3x.
\end{equation}

Using the Euler equation \eqref{eq:euler},
\begin{equation}
K'
=
-\mathcal H\int \,\rho_c u^2 \, \mathrm{d}^3x
-
\int\,\rho_c
\bm u\cdot\bm\nabla\Psi \, \mathrm{d}^3x.
\end{equation}

Using the definition (\ref{eq:kinetic}), we finally obtain
\begin{equation}
K'+2\mathcal HK
=
-\int \,\rho_c
\bm u\cdot\bm\nabla\Psi\, \mathrm{d}^3x.
\label{eq:kinetic_evolution}
\end{equation}
This is the same relation as that obtained in GR, indicating that the present model does not introduce any additional terms into the evolution equation for the kinetic energy.\\

\paragraph{Potential energy and its evolution:\\}\leavevmode

We define the gravitational interaction energy as
\begin{equation}
U=
\frac{1}{2}
\int \, \delta\rho\,\Psi \, \mathrm{d}V_{\rm phys}.
\end{equation}
Since $dV_{\rm phys}=a^3(\eta)\mathrm{d}^3x$, we obtain
\begin{equation}
U=
\frac12\int \,\delta\rho_c\Psi \, \mathrm{d}^3x.
\label{eq:potential_definition}
\end{equation}

Differentiating with respect to the conformal time,
\begin{equation}
U' = \frac{1}{2}\int 
\left(
\delta\rho_c'\Psi+
\delta\rho_c\Psi'
\right) \, \mathrm{d}^3x.
\label{eq:U_derivative}
\end{equation}
To simplify this expression, we use the symmetry of the spatial Laplacian. For functions satisfying appropriate boundary $\int \,f\nabla^2g \,\mathrm{d}^3x = \int \,g\nabla^2f\, \mathrm{d}^3x$. 

Using the modified Poisson equation \eqref{eq:poisson_C}, $\delta\rho_c=a(\eta) \, C(\eta) \, \nabla^2\Psi$, and the symmetry of the Laplacian, the previous relation is given by 
\begin{equation}
    U'= \frac{1}{2}\int \, \delta\rho_c'\Psi \, \mathrm{d}^3x+\frac{1}{2} \,C(\eta) \, a(\eta) \int \, \Psi \nabla^2 \Psi'\, \mathrm{d}^3x.  
    \label{Ulinha}
\end{equation}

Differentiating the modified Poisson equation (\ref{eq:poisson_C}), we obtain
\begin{equation}
\nabla^2\Psi' = \frac{\delta \rho_c'}{a(\eta) C(\eta)}-\mathcal{H} \frac{\delta \rho_c}{a(\eta) C(\eta)}-\frac{C'(\eta)}{C(\eta)} \frac{\delta \rho_c}{a(\eta) C(\eta)}. 
\end{equation}
Replacing this result into Equation (\ref{Ulinha}), and considering the potential energy definition (\ref{eq:potential_definition}), one can find 
\begin{equation}
    U' +\mathcal{H} U+\frac{C'(\eta)}{C(\eta)}U=\int \, \delta\rho_c'\Psi \, \mathrm{d}^3x.
    \label{7.22}
\end{equation}

Let us now simplify $\int \, \delta\rho_c'\Psi \, \mathrm{d}^3x$. Applying the relation (\ref{eq:continuity_comoving}), this integral can be written as $-\int \, \rho_c\Psi \nabla\cdot\bm u \, \mathrm{d}^3x$.

We now use the vector identity $\nabla\cdot(\Psi\bm u)=\nabla\Psi\cdot \bm u +\Psi \nabla\cdot\bm u $. Integrating over the spatial volume, using the divergence theorem, and assuming periodic boundary conditions the surface contribution
vanishes. Thus,  $ \int \Psi \nabla\cdot\bm u \, \mathrm{d}^3x=-\int \nabla\Psi\cdot \bm u \, \mathrm{d}^3x $. Therefore, the right hand side of the Equation (\ref{7.22}) is $\int \rho_c\bm u\cdot\nabla\Psi \, \mathrm{d}^3x$. 

Using now the definition of $C(\eta)$, and the background constraint (\ref{Constraint-Backg}), it is possible to see that $\frac{C'(\eta)}{C(\eta)}=\frac{\eta_\text{slip}'}{\eta_\text{slip}+1}-2A$. 

Therefore, the evolution equation for the potential energy (\ref{7.22}) is given by 
\begin{equation}
    U'+\mathcal{H}U+\left( \frac{\eta_\text{slip}'}{\eta_\text{slip}+1}-2A \right) U=\int \rho_c\bm u \cdot\nabla\Psi \, \mathrm{d}^3x. 
    \label{eq:potential_evolution}
\end{equation}
In contrast to GR, an additional contribution associated with the Weyl component emerges in this expression.\\

\paragraph{Combining kinetic and potential energies:\\}\leavevmode

Combining Equations (\ref{eq:kinetic_evolution}) and (\ref{eq:potential_evolution}), we obtain the generalized Layzer--Irvine equation: 
\begin{equation}
    K'+U'+\mathcal{H}\left(2K+U-2\frac{A}{\mathcal{H}}\right)=- \frac{\eta_\text{slip}'}{\eta_\text{slip}+1} U.
\end{equation}

To express this relation in terms of physical time, we use the transformations $\mathrm{d}t=a\, \mathrm{d}\eta$ and $\mathcal{H}=a\,H_\text{phys}$, which yield
\begin{equation}
    \dot{K}+\dot{U}+H_\text{phys}\left(2K+U -2\frac{A_\text{phys}}{H_\text{phys}} \right) = - \frac{\dot{\eta}_\text{slip}}{\eta_\text{slip}+1} U=,
\end{equation}
where $A_\text{phys}=A/a $. 

Further investigations of the generalized Layzer--Irvine equation may provide valuable insights into the impact of Weyl non-metricity on the dynamics of cosmic structures. In particular, it would be interesting to study its implications for different cosmological backgrounds and specific models of \(f(\bar{R})\) gravity, including inflationary and late-time accelerated expansion scenarios. Future work could also explore analytical and numerical solutions of the generalized equation, assessing how the additional Weyl dependent contribution affects the evolution of kinetic and gravitational potential energies during structure formation. Finally, confronting these predictions with observational data could help determine whether the effects of the Weyl connection lead to distinguishable signatures in the growth of cosmic structures.

\section{Conclusion}

In this work, we investigate cosmological perturbations in \(f(\bar{R})\) gravity formulated within the Weyl connection framework, focusing on the role of non-metricity in the background cosmological dynamics and in the evolution of scalar, vector, and tensor perturbations. Starting from the field equations of the theory, we have derived the corresponding background equations and examined the conditions under which accelerated expansion and quasi-de Sitter inflation can be occur.

At the background level, we have introduced a set of dimensionless parameters, \(\epsilon\), \(\epsilon_F\), and \(s_A\), which provide a convenient description of the cosmological expansion and the contribution of the Weyl vector. Their relation reveals that the Weyl related parameters are not independent and that the slow-roll condition does not, by itself, require the Weyl contribution to be negligible. In particular, we have identified two distinct inflationary regimes. In the first, the suppression of the normalized matter contribution is imposed directly, allowing the Weyl related parameters to remain non-negligible. In the second, the Weyl sector is assumed to evolve slowly, with \(|\epsilon_F| \ll 1\) and \(|s_A| \ll 1\), so that the background dynamics approaches the corresponding GR behavior.

A more detailed investigation of the background dynamics should be pursued. In particular, specific inflationary models within the \(f(\bar{R})\) Weyl connection framework should be considered, with emphasis on their corresponding background solutions and dynamical evolution throughout the inflationary epoch. Such an analysis would provide a deeper understanding of the conditions under which the different inflationary regimes discussed above can arise in concrete models, as well as of their implications for the evolution of the Universe.

We have subsequently derived the linear cosmological perturbation equations by performing a SVT decomposition. An important result concerns the vector sector: the constraint equation associated with the Weyl vector requires its transverse perturbation to vanish, \(\hat{\Sigma}_i=0\). Therefore, the Weyl connection does not introduce an independent transverse vector degree of freedom. Nevertheless, it affects the evolution of the metric vector perturbations by modifying their effective friction term. In the absence of vector anisotropic stress, this modification can significantly change their damping during inflation. In particular, the standard decay proportional to \(a^{-2}\) is recovered in the regime where the Weyl contribution is small, whereas a different evolution is possible when the Weyl sector provides a non-negligible contribution.

For tensor perturbations, we have shown that the Weyl connection does not modify the propagation speed of gravitational waves, which remains equal to the speed of light, \(c_T=1\). Its effect instead appears in the friction term of the tensor evolution equation, through the combination \(\mathcal{H}-A\). This contribution can modify the damping of gravitational waves and, consequently, the evolution of their time dependent mode. During inflation, the constant super-horizon tensor mode remains present in both regimes considered. However, the decaying mode depends on the background Weyl contribution: in the first inflationary regime, it can decay more slowly than in GR, whereas in the second regime the standard behavior, proportional to \(a^{-3}\), is recovered. These results illustrate how the Weyl connection can modify the evolution of gravitational wave amplitudes without changing their propagation speed.

We have also explored some phenomenological consequences of the scalar metric perturbations by introducing the gravitational slip parameter, the effective Newton coupling, and the lensing potential. In the sub-horizon and quasi-static regime, the effective lensing parameter is directly related to the background model function \(F(\bar{R})\). This provides a useful starting point for investigating possible observational signatures through weak gravitational lensing and cosmic microwave background lensing. The effective Newton coupling provides a useful description of the gravitational interaction experienced by matter, while the gravitational slip parameter characterizes the relation between the two metric potentials. Both quantities are relevant for understanding the phenomenology of modified gravity and its implications for the growth of matter perturbations.

Finally, using the sub-horizon and quasi-static approximations for pressureless matter, we have derived a generalized Layzer--Irvine equation describing the evolution of kinetic and gravitational potential energies in this framework. While the evolution equation for the kinetic energy retains the same form as in GR, the potential energy equation acquires an additional contribution associated with the Weyl sector and the time evolution of the gravitational slip. This leads to a modified relation between the kinetic and potential energies, providing a new perspective on the influence of Weyl non-metricity on the dynamics of cosmic structures.

Several aspects of the present framework deserve further investigation. In particular, a more detailed study of scalar perturbations should be carried out within specific cosmological and inflationary models, including the analysis of their background solutions, stability properties, and dynamical evolution. Such an analysis would also allow us to investigate different functional forms of \(f(\bar{R})\) and determine their impact on the evolution of cosmological perturbations. Furthermore, the generalized Layzer--Irvine equation opens the possibility of studying the evolution of cosmic structures in different cosmological backgrounds through analytical and numerical solutions, as well as assessing its predictions against observational data. These developments could help establish whether the effects associated with the Weyl connection lead to distinguishable signatures in the early- and late-time evolution of the Universe.

\appendix
\section{Relevant Quantities}\label{Quantities}

The metric is given by
\begin{equation}
	ds^2= a^2(\eta) \left( -(1+2\Psi)\mathrm{d}\eta^2-2\hat{\Phi}^i \mathrm{d}\eta \mathrm{d}x^i +((1-2\Phi)\delta_{ij}+2\hat{E}_{ij})\mathrm{d}x^i\mathrm{d}x^j \right),
\end{equation}
where $a(\eta)$ is the scalar factor in comoving time, $\Psi$ and $\Phi$ are the metric scalar perturbations, $\hat{\Phi}^i$ is the metric vector perturbation, and $\hat{E}_{ij}$ is the metric tensorial perturbation. 

I will denote with $\tilde{g}_{\mu\nu}$ the background metric and $g_{\mu\nu}$ the perturbed metric. 

Non-vanished metric components, in first order approximation: 
\begin{subequations}
	\begin{align}
&\tilde{g}_{00}=-a^2(\eta), \quad \delta g_{00}^{(s)}=-2a^2(\eta)\Psi\\
&\qquad  \qquad \qquad \quad \hspace{0.1cm} \delta g_{0i}^{(v)}=\delta g_{i0}^{(v)}=-a^2(\eta) \hat{\Phi}_i\\
&\tilde{g}_{ij}=a^2(\eta)\delta_{ij}, \quad \delta g_{ij}^{(s)}=-2a^2(\eta)\Phi \delta_{ij}, \quad \delta g_{ij}^{(t)}=2 a^2(\eta) \hat{E}_{ij}\\
&\tilde{g}^{00}=-a^{-2}(\eta), \hspace{0.2cm} \delta g^{(s)00}=2a^{-2}(\eta)\Psi\\
&\qquad  \qquad \qquad \quad \hspace{0.15cm} \delta g^{(v)0i}=\delta g^{(v)i0}=-a^2(\eta) \hat{\Phi}^i\\
&\tilde{g}_{ij}=a^{-2}(\eta)\delta^{ij}, \hspace{0.2cm} \delta g^{(s)ij}=2a^{-2}(\eta)\Phi \delta^{ij}, \quad \delta g^{(t)ij}=-2 a^{-2}(\eta) \hat{E}^{ij}\\
	\end{align}
\end{subequations}

Non-vanished Christoffel symbols: 
\begin{subequations}
	\begin{align}
	&\tilde{\Gamma}^0_{00}=\mathcal{H}, \quad \delta{\Gamma^{(s)}}^0_{00}=\Psi' \\
	&\qquad \qquad \hspace{0.5cm} \delta {\Gamma^{(s)}}^0_{0i}=\partial_i \Psi, \delta {\Gamma^{(v)}}^0_{0i}=-\mathcal{H}\hat{\Phi}_i\\
    &\tilde{\Gamma}^0_{ij}=\mathcal{H}\delta_{ij}, \hspace{0.2cm} \delta{\Gamma^{(s)}}^0_{ij}=-\left( \Phi'+2\mathcal{H}(\Phi+\Psi) \right)\delta_{ij}, \delta{\Gamma^{(v)}}^0_{ij}=\frac{1}{2}\left(\partial_i \hat{\Phi}_j+\partial_j \hat{\Phi}_i\right), \delta{\Gamma^{(t)}}^0_{ij}=\hat{E}_{ij}'+2\mathcal{H}\hat{E}_{ij}\\
	&\qquad \qquad \hspace{0.5cm} \delta {\Gamma^{(s)}}^i_{00}=\partial^i\Psi, \delta {\Gamma^{(v)}}^i_{00}=-\left( {\hat{\Phi}}^{i'}+\mathcal{H}\hat{\Phi}^i \right) \\
	&\tilde{\Gamma}^i_{j0}=\mathcal{H}\delta^i_j, \hspace{0.5cm} \delta{\Gamma^{(s)}}^i_{j0}=-\Phi'\delta^i_j, \delta{\Gamma^{(v)}}^i_{j0}=\frac{1}{2}\left(\partial^i \hat{\Phi}_j-\partial_j \hat{\Phi}^i\right), \delta{\Gamma^{(t)}}^i_{j0}={\hat{E}^i}_j\\
	&\qquad \qquad \hspace{0.5cm} \delta {\Gamma^{(s)}}^i_{jk}=-2\delta^i_{(j}\partial_{k)}\Phi+\delta_{jk}\delta^{il}\partial_l\Phi, \delta {\Gamma^{(v)}}^i_{jk}= \mathcal{H}\hat{\Phi}^i \delta_{jk}, \delta {\Gamma^{(t)}}^i_{jk}= \partial_j\hat{E}^i_k+\partial_k \hat{E}^i_j-\partial^i\hat{E}_{jk}. 
	\end{align}
\end{subequations}

Non-vanished Ricci components: 
\begin{subequations}
	\begin{align}
	&\tilde{R}_{00}=-3\mathcal{H}', \quad \delta R^{(s)}_{00}=\nabla^2\Psi+3\mathcal{H}\left( \Phi'+\Psi' \right)+3\Phi''\\
    & \qquad \qquad \qquad \delta R^{(s)}_{0i}=2\partial_i\left( \Phi'+\mathcal{H}\Psi \right), \delta R^{(v)}_{0i}=\frac{1}{2}\nabla^2(\hat{\Phi}_i)-(\mathcal{H}'+2\mathcal{H}^2)\hat{\Phi}_i\\
	&\tilde{R}_{ij}=\left( \mathcal{H}'+2\mathcal{H}^2 \right)\delta_{ij}, \\
    &\qquad \qquad \qquad   \delta R^{(s)}_{ij}=\left( -\Phi'' +\nabla^2\Phi -2(\mathcal{H}'+2\mathcal{H}^2)(\Phi+\Psi)-\mathcal{H}\Psi'-5\mathcal{H}\Phi' \right)\delta_{ij}+\partial_i\partial_j(\Phi-\Psi)\\
    & \qquad \qquad \qquad \delta R^{(v)}_{ij}=\partial_{(i} \hat{\Phi}_{j)}'+2\mathcal{H}\partial_{(i}\hat{\Phi}_{j)}\\
    & \qquad \qquad \qquad \delta R^{(t)}_{ij}=\hat{E}_{ij}''+2\mathcal{H}\hat{E}_{ij}'+2(\mathcal{H}'+2\mathcal{H}^2)\hat{E}_{ij}-\nabla^2(\hat{E}_{ij})
    \end{align}
\end{subequations}

Ricci Scalar: 
\begin{equation}
\tilde{R}= 6 a^{-2}(\eta)(\mathcal{H}'+\mathcal{H}^2), \quad \delta R=a^{-2}(\eta)\left[ 4\nabla^2\Phi-2\nabla^2\Psi-12(\mathcal{H}'+\mathcal{H}^2)\Psi-6\Phi''-6\mathcal{H}(3\Phi'+\Psi') \right] 
\end{equation}

Weyl vector: 
Considering this background configuration, the compatible background Weyl vector is $\tilde{A}_\mu=\left(2A(\eta),0,0,0 \right)$. The perturbed Weyl vector is such that 
\begin{equation}
    \delta A_\mu=\left(\delta A(\eta,\mathrm{x}),\delta A_i(\eta,\mathrm{x})\right).
\end{equation}
The Weyl vector, to first order, with its index raised, is such that
\begin{subequations}
	\begin{align}
    &\tilde{A}^\mu=\left(-2a^{-2}(\eta)A(\eta),0,0,0\right),\\
    &\delta A^0=a^{-2}(\eta)\left( -\delta A+4A\Psi\right),\\
    &\delta A^i=a^{-2}(\eta)\left( \delta^{ij} \delta A_j-2A\hat{\Phi}^i \right). 
    \end{align}
\end{subequations}
Performing SVT-decomposition, we have $\delta A_i=\partial_i\Sigma+\hat{\Sigma}_i$, where $\partial^i\hat{\Sigma}_i=0$. 
So, 
\begin{subequations}
	\begin{align}
    &\delta A^{(s)}_0=\delta A\\
    &\delta A^{(s)}_i=\partial_i\Sigma, \quad A^{(v)}_i=\hat{\Sigma}_i,\\
    &\delta A^{(s)0}=a^{-2}(\eta)\left( -\delta A+4A\Psi\right),\\
    &\delta A^{(s)i}=a^{-2}(\eta)\partial^i\Sigma,\quad \delta A^{(v)i}=a^{-2}(\eta) \left( \hat{\Sigma}^i-2A\hat{\Phi}^i \right). 
    \end{align}
\end{subequations}

Non-vanished Weyl connection corrections:
\begin{subequations}
	\begin{align}
    &\tilde{\bar{\bar{\Gamma}}}^0_{00}=-A, \quad {\delta \bar{\bar{\Gamma}}^{(s)}}^0_{00}=-\frac{1}{2}\delta A,\\
    &\qquad \qquad \qquad \qquad \delta {\bar{\bar{\Gamma}}^{(s)}}^0_{0i}=-\frac{1}{2}\partial_i\Sigma, \quad {\delta \bar{\bar{\Gamma}}^{(v)}}^0_{0i}=-\frac{1}{2}\hat{\Sigma}_i+A\hat{\Phi}_i,\\
    &\tilde{\bar{\bar{\Gamma}}}^0_{ij}=-A\delta_{ij}, \hspace{0.1cm} {\delta \bar{\bar{\Gamma}}^{(s)}}^0_{ij}=-\left( \frac{1}{2}\delta A-2A(\Phi+\Psi) \right)\delta_{ij}, \quad {\delta \bar{\bar{\Gamma}}^{(t)}}^0_{ij}=-2A\hat{E}_{ij},\\
    &\qquad \qquad \qquad \qquad {\delta \bar{\bar{\Gamma}}^{(s)}}^i_{00}=-\frac{1}{2}\partial^i\Sigma, \quad {\delta \bar{\bar{\Gamma}}^{(v)}}^i_{00}=-\frac{1}{2}\hat{\Sigma}^i+A\hat{\Phi}^i,\\
    &\tilde{\bar{\bar{\Gamma}}}^i_{0j}=-A\delta^i_j, \hspace{0.15cm} {\delta \bar{\bar{\Gamma}}^{(s)}}^i_{0j}=-\frac{1}{2}\delta A \delta^i_j,\\
    &\qquad \qquad \qquad \qquad {\delta \bar{\bar{\Gamma}}^{(s)}}^i_{jk}=-\delta^i_{(j}\partial_{k)}\Sigma+\frac{1}{2}\delta_{jk}\partial^i\Sigma, \quad {\delta \bar{\bar{\Gamma}}^{(v)}}^i_{jk}=-\delta^i_{(j}\hat{\Sigma}_{k)}+\frac{1}{2}\delta_{jk}\left(\hat{\Sigma}^i-2A\hat{\Phi}^i \right).
    \end{align}
\end{subequations}

Non-vanished Ricci correction components: 
\begin{subequations}
	\begin{align}
    &\tilde{\bar{\bar{R}}}_{00}=3A', \quad \delta \bar{\bar{R}}_{00}=\frac{3}{2}\delta A'-\frac{1}{2}\nabla^2\Sigma-3A(\Phi'+\Psi')\\
    & \qquad \qquad \qquad \hspace{0.6cm} \delta \bar{\bar{R}}^{(s)}_{(0i)}=\partial_i\left( \frac{1}{2}\Sigma'+\left( A-\mathcal{H} \right)\Sigma-2A\Psi+\frac{1}{2}\delta A \right),\\
    & \qquad \qquad \qquad \hspace{0.6cm} \delta \bar{\bar{R}}^{(v)}_{(0i)}=\frac{1}{2}\hat{\Sigma}_i'+\left( A-\mathcal{H} \right)\hat{\Sigma}_i+\left( A'+4\mathcal{H}A-2A^2 \right)\hat{\Phi}_i\\
    & \tilde{\bar{\bar{R}}}_{ij}=-\left( A'+4\mathcal{H}A-2A^2 \right)\delta_{ij},\\
    &\hspace{-0.5cm} \delta \bar{\bar{R}}^{(s)}_{(ij)}=\left( -\frac{1}{2}\delta A'+A(\Psi'+5\Phi')+\frac{1}{2}\nabla^2\Sigma+2\left( A'+4\mathcal{H}A-2A^2 \right)(\Psi+\Phi)-2(\mathcal{H}-A)\delta A \right)\delta_{ij}+\partial_i\partial_j\Sigma\\
    & \delta \bar{\bar{R}}^{(v)}_{(ij)}=\partial_{(i}\hat{\Sigma}_{j)}-2A\partial_{(i}\hat{\Phi}_{j)}, \quad  \delta \bar{\bar{R}}^{(t)}_{(ij)}=-2A\hat{E}_{ij}'-2\left( A'+4\mathcal{H}A-2A^2 \right)\hat{E}_{ij}.   
    \end{align}
\end{subequations}

Scalar curvature correction: 
\begin{subequations}
	\begin{align}
    & \tilde{\bar{\bar{R}}}=-6a^{-2}(\eta)\left( A'+2\mathcal{H}A-A^2 \right),\\
    & \delta \bar{\bar{R}}=3a^{-2}(\eta)\left( -\delta A'+2A(\Psi'+3\Phi')+\nabla^2\Sigma-2(\mathcal{H}-A)\delta A+4\left( A'+2\mathcal{H}A-A^2 \right)\Psi \right)
    \end{align}
\end{subequations}

Energy--momentum tensor: 
\begin{subequations}
	\begin{align}
    & \tilde{T}_{00}=a^2(\eta)\rho, \quad \delta T^{(s)}_{00}=a^2(\eta)\left( \delta\rho+2\rho\Psi \right),\\
    & \delta T^{(s)}_{0i}=-a^2(\eta)(\rho+P)\partial_i v, \quad \delta T^{(v)}_{0i}=-a^2(\eta)\left( (\rho+P)\hat{v}_i-P\hat{\Phi}_i \right)\\
    & \tilde{T}_{ij}=a^2(\eta)\tilde{P}\delta_{ij}, \quad \delta T^{(s)}_{ij}=a^2(\eta)\left( (\delta P-2P\Phi)\delta_{ij}+\partial_{<i}\partial_{j>}\Pi \right)\\
    & \delta T^{(v)}_{ij}=a^2(\eta)\partial_{(i}\hat{\Pi}_{j)}, \quad \delta T^{(t)}_{ij}=a^2(\eta)\left( \hat{\Pi}_{ij}+2P\hat{E}_{ij} \right),\\
    & \tilde{T}^{00}=a^{-2}(\eta)\rho, \quad \delta T^{(s)00}=a^{-2}(\eta)\left( \delta\rho-2\rho\Psi \right),\\
    & \delta T^{(s)0i}=-a^{-2}(\eta)(\rho+P)\partial^i v, \quad \delta T^{(v)0i}=-a^{-2}(\eta) (\rho+P)\hat{v}^i\\
    & \tilde{T}^{ij}=a^{-2}(\eta)\tilde{P}\delta^{ij}, \quad \delta T^{(s)ij}=a^{-2}(\eta)\left( (\delta P+2P\Phi)\delta^{ij}+\partial^{<i}\partial^{j>}\Pi \right)\\
    & \delta T^{(v)ij}=a^{-2}(\eta)\partial^{(i}\hat{\Pi}^{j)}, \quad \delta T^{(t)ij}=a^{-2}(\eta)\left( \hat{\Pi}^{ij}-2P\hat{E}^{ij} \right),
    \end{align}
\end{subequations}
where $\partial_{<i}\partial_{j>}\Pi=\left( \partial_i\partial_j-\frac{1}{3}\delta_{ij}\nabla^2 \right)\Pi$.

\section*{Acknowledgments}
	ML acknowledges support from Fundo Regional da Ciência e Tecnologia and Azores Government through the Fellowship M3\.1.a/F/031/2022, and from FCT/Portugal and the Recovery and Resilience Plan (PRR), through CAMGSD, projects UID/04459/2025 and UID/PRR/04459/2025, and the H2020-MSCA-2022-SE project EinsteinWaves, GA No.101131233.

\bibliographystyle{plain} 
\bibliography{sample}

\end{document}